%% file: main.tex
\documentclass[journal]{IEEEtran}

\usepackage{amsmath,amssymb,amsfonts}
\usepackage{graphicx}
\graphicspath{{figures/}}
\usepackage{booktabs}
\usepackage{multirow}
\usepackage[caption=false,font=footnotesize]{subfig}
\usepackage{cite}
\usepackage[hyphens]{url}
\usepackage{orcidlink}

\usepackage{xcolor}

\begin{document}
\bstctlcite{ieeeReferenceStyle}

\title{SynthASD: Synthetic Data Generation and Selection
for Anomalous Sound Detection}

\author{Wenrui~Liang\orcidlink{0009-0004-3585-7896}, Anbai~Jiang\orcidlink{0009-0009-0395-994X}, Xinhu~Zheng\orcidlink{0009-0001-5918-3361},
        Pingyi~Fan\orcidlink{0000-0002-0658-6079}, Cheng~Lu, Xie~Chen\orcidlink{0000-0001-7423-617X}, Yanmin~Qian\orcidlink{0000-0002-0314-3790},
        Jia~Liu, and~Wei-Qiang~Zhang\orcidlink{0000-0003-3841-1959}%
        \thanks{This work was supported by the National Natural Science Foundation of China under Grant No. 62276153. \emph{(Corresponding author: Wei-Qiang Zhang.)}}%
        \thanks{W. Liang, A. Jiang, P. Fan, J. Liu, and W.-Q. Zhang are with the Department of Electronic Engineering, Tsinghua University, Beijing, China. W.-Q. Zhang is also with the Institute for Embodied Intelligence and Robotics, Tsinghua University.}%
        \thanks{X. Zheng, X. Chen, and Y. Qian are with the Department of Computer Science and Engineering, Shanghai Jiao Tong University, Shanghai, China.}%
        \thanks{C. Lu is with School of Economics and Management, North China Electric Power University, Beijing, China.}}


\maketitle

\begin{abstract}
Anomalous sound detection (ASD) aims to determine whether a machine is
operating normally from its sounds, supporting condition monitoring and
predictive maintenance in industrial settings. Because machine faults are
rare and diverse, ASD systems are typically trained only on normal
recordings. These recordings are often scarce and
unevenly distributed across operating conditions, so some conditions are
represented by very few samples. A detector trained on such data may
misclassify normal sounds from underrepresented conditions as anomalous.
We propose \textsc{SynthASD}, a framework that augments the real training
data with generated normal samples. A flow-matching generator, conditioned
directly on the machine type and operating attributes rather than on text
prompts, synthesizes normal samples for any specified condition without
reference recordings, providing a pool of candidates for every condition. To further
improve data quality, we use two selection methods. The first uses a
classifier trained on real recordings to keep candidates whose predicted
condition matches the target condition. The second clusters the candidates
in the embedding space of a pretrained audio encoder and keeps one
representative per cluster, so that the selected samples cover diverse
acoustic patterns within each condition.
Adding the selected samples improves the harmonic mean over training on
real data alone in all three years of DCASE Task~2, from 71.08\% to
71.91\% in 2023, from 64.42\% to 64.75\% in 2024, and from 62.23\% to
62.65\% in 2025. On DCASE 2023, SynthASD achieves the highest
evaluation-set (76.48\%) and overall (71.91\%) scores among published
systems. Extensive ablation experiments
further analyze the contributions of the generated samples and the
selection methods.
\end{abstract}


\input{sections/01_introduction}
\input{sections/02_related_work}
\input{sections/03_method}
\input{sections/04_experiments}
\input{sections/05_results}
\input{sections/06_conclusion}

\section*{Declaration}
During the preparation of this work the authors used ChatGPT and Claude in order to improve language and Fig.1. After using these tools, the authors reviewed and edited the content as needed and take full responsibility for the content of the publication.


\bibliographystyle{IEEEtran}
\bibliography{references}

\end{document}

%% file: sections/01_introduction.tex
\section{Introduction}
\label{sec:introduction}

\IEEEPARstart{A}{nomalous} sound detection (ASD) determines whether a
machine is operating normally from its sounds and supports condition
monitoring and predictive maintenance in industrial settings. Because
faults are rare and diverse, anomalous recordings are difficult to
collect. Detectors are therefore commonly trained only with normal
recordings and must detect unknown anomalies~\cite{koizumi2020dcase}.
Machine sounds, however, can change with operating and environmental
conditions~\cite{tanabe2021mimiidue,kawaguchi2021dcase}. In the MIMII DG
dataset, for example, each machine is recorded under different parameter
values, such as rotation velocity or attached weight, or under different
background noise, and such differences can degrade detection
performance~\cite{dohi2022mimiidg}. If some conditions are poorly represented
in the normal training data, the detector generalizes poorly to them and
may misclassify their normal sounds as anomalous.

Such poor representation is common because normal recordings are scarce
and unevenly distributed across conditions. Task~2 of the Detection and
Classification of Acoustic Scenes and Events (DCASE) Challenge is designed
to evaluate detection under this imbalance. For each machine type, the
conditions are divided into a source domain and a target domain that
differ in operating or recording conditions, and only ten of the 1,000
normal training recordings come from the target
domain~\cite{dohi2023dcase,nishida2024dcase,nishida2025dcase}. The
imbalance also appears among finer conditions defined by machine type and
operating attributes. In DCASE 2023, 37 of 167 such conditions have a
single training recording, together accounting for 0.26\% of the real
training data. A direct way to improve detection is thus to provide more
training data for these underrepresented conditions.

Two lines of work can alleviate this scarcity. The first makes better use
of the available recordings through pretrained models. A pretrained audio
encoder~\cite{chen2023beats,han2025generalized,fan2025fisher} serves as a
feature extractor: it can be fine-tuned on the normal recordings, and its
features are scored with methods such as $k$-nearest neighbors (kNN) to
detect anomalies~\cite{saengthong2025generic}. These models extract more from
limited data, but they do not increase the training data for
underrepresented conditions. The second line increases the training data
itself. Mixing source- and target-domain recordings is one such
augmentation~\cite{fujimura2023flow}. Because the mixed samples are
recombined from existing recordings, the variation they add remains
bounded by the recordings available for each condition. Generative models
can go further by synthesizing new normal samples for a specified
condition.

Several studies have used generated audio in ASD. Metadata-assisted
audio generation fine-tunes AudioLDM on captions built from machine
metadata and uses the generated normal and anomalous sounds to tune a
detector~\cite{zhang2024metadataasd}. RefGEN~\cite{liang2026refgen}, our
earlier work, conditions TangoFlux on a caption and a real reference
recording to generate normal samples for detector training. In both
methods, the condition reaches the generator as text, but each caption is
produced by filling a fixed template with the machine type and attribute
labels, so it carries no information beyond the labels themselves. A
general-purpose text encoder must then map attribute values, such as a
model number or a voltage, to distinct machine conditions. Conditioning
the generator directly on the labels may therefore specify the condition
more directly. Class-conditional image generators trained with flow
matching produce high-quality samples for a given class
label~\cite{lipman2023flow,li2025jit}. A generator conditioned in this way
on the machine type and operating attributes could supply new normal
samples for every condition, including underrepresented ones, without
reference audio. It can also generate the spectral features used by the
detector directly, rather than waveforms.

More generated samples, however, do not necessarily make better training
data, and the selection of generated samples has received little study in
ASD. RefGEN selects generated samples,
hereafter called candidates, before detector training. Its
classifier-based selection keeps candidates whose label predicted by an
independent classifier matches the requested condition. On DCASE 2023,
this selection improved detection over training with all candidates,
showing that which candidates enter training affects the detector.
Classifier-based selection, however, checks only label agreement. It may
keep several candidates with nearly identical spectra, so the selected set
may repeat a few acoustic patterns of the condition. RefGEN did not examine
whether selecting acoustically diverse candidates improves detection.

We propose \textsc{SynthASD}, which generates normal samples conditioned
directly on the machine type and operating attributes and studies how to
select candidates for detector training. The main contributions are as
follows.
\begin{itemize}
 \item \emph{Label-conditioned generation.} To supply new samples for
 every condition, we adapt a Just image Transformer
 (JiT)~\cite{li2025jit} trained with flow matching. Instead of text
 prompts, the generator is conditioned directly on the machine type and
 available operating attributes. It produces normal samples from noise in
 the filter-bank feature space of the detector, without reference audio.
 \item \emph{A systematic study of candidate selection.} We study two
 selection methods. Classifier-based selection keeps candidates whose
 condition predicted by an independent classifier matches the target
 condition. Clustering-based selection clusters the candidates of each
 condition in the embedding space of a frozen BEATs encoder and keeps one
 representative per cluster, so that the selected candidates cover
 diverse acoustic patterns within the condition.
 \item \emph{Experimental validation.} On DCASE Task~2 from 2023 to 2025,
 SynthASD improves detection performance over training on the original
 data in every year. On DCASE 2023, it achieves the highest
 evaluation-set and overall scores among published systems. Extensive
 ablation experiments analyze the contributions of the generated samples
 and the selection methods.
\end{itemize}

Section~\ref{sec:related} reviews related work.
Section~\ref{sec:method} introduces the framework.
Sections~\ref{sec:experiments} and~\ref{sec:results} describe the experiments
and analyze the results. Section~\ref{sec:conclusion} concludes the paper.

%% file: sections/02_related_work.tex
\section{Related Work}
\label{sec:related}

\begin{figure*}[!t]
 \centering
 \includegraphics[width=\textwidth]{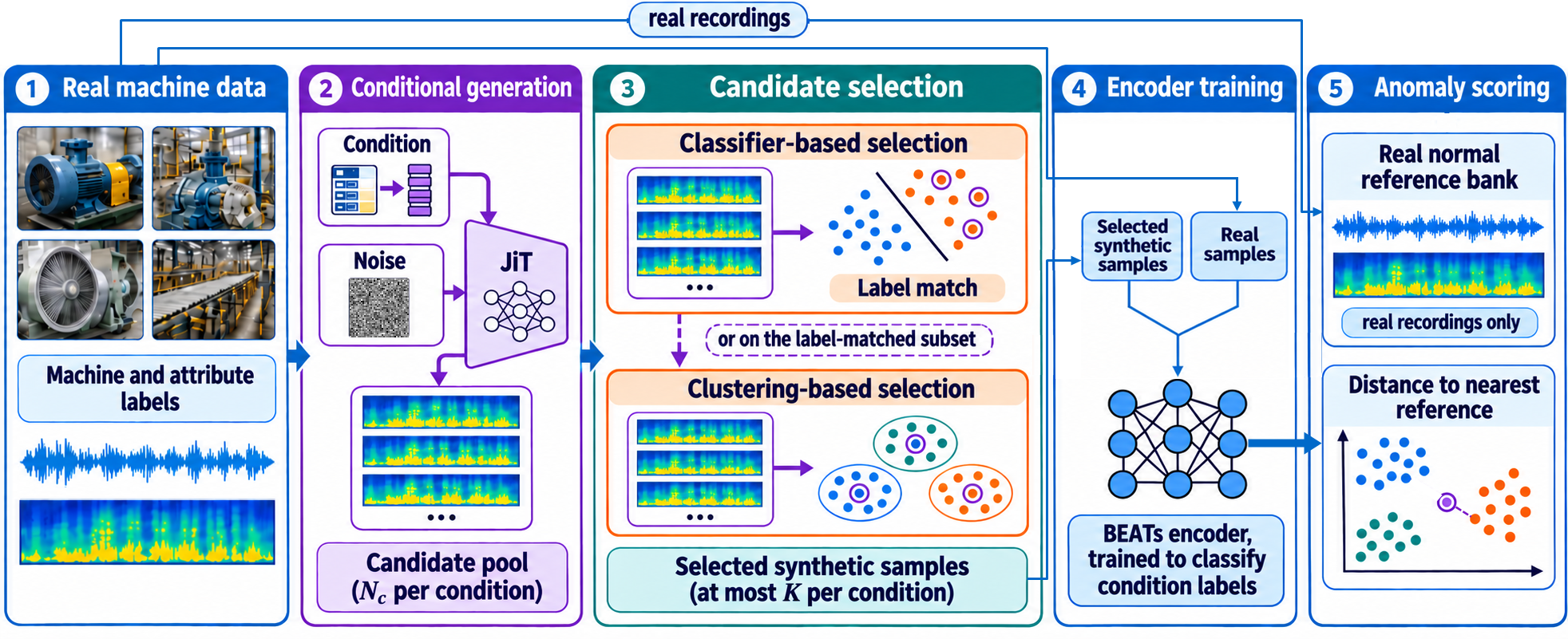}
 \caption{Overview of SynthASD. The generator produces a candidate pool
 for each condition, and classifier-based or clustering-based selection
 keeps at most $K$ candidates per condition. The encoder is trained on the
 real training samples together with the selected synthetic samples,
 and the reference bank contains only real training recordings.}
 \label{fig:overview}
\end{figure*}

\subsection{ASD with Limited Normal Data}

ASD benchmarks have moved from detecting faults under fixed conditions to
detecting them under changing conditions with limited normal data. MIMII
introduced recordings of normal and anomalous valves, pumps, fans, and
slide rails under realistic factory noise~\cite{purohit2019mimii}, and
DCASE 2020 Task~2 formalized unsupervised ASD as learning from normal sounds
and assigning an anomaly score to each test recording~\cite{koizumi2020dcase}.
ToyADMOS2 varies operating speed, machine components, and microphone
placement to study how such changes affect detection~\cite{harada2021toyadmos2},
and MIMII DUE contains source and target domains created by changes in
operating and environmental conditions~\cite{tanabe2021mimiidue}. DCASE
2023--2025 further require first-shot generalization to machine types
excluded from development~\cite{dohi2023dcase,nishida2024dcase,nishida2025dcase}.

Detectors for these benchmarks can be broadly divided into inlier models
and discriminative embedding models. Inlier models learn the distribution
of normal sounds and score deviations from it, for example by predicting a
missing spectrogram frame from the surrounding
frames~\cite{suefusa2020interpolation} or by scoring autoencoder
reconstruction errors with a selective Mahalanobis
distance~\cite{harada2023firstshot}. Discriminative embedding models train
auxiliary machine, section, or attribute classifiers and obtain anomaly
scores from class likelihoods, prototypes, or nearest-neighbor distances.
DCASE 2021 showed that successful systems commonly combined both
approaches with outlier exposure~\cite{kawaguchi2021dcase}. A normalizing
flow trained to assign higher likelihood to the target machine than to
other machines of the same type connects the two
approaches~\cite{dohi2021flowasd}, and modeling source- and target-domain
embedding distributions separately allows test sounds to be scored by
negative log-likelihood~\cite{wilkinghoff2021distributions}.

To cope with limited data, adapting pretrained models has recently become
a dominant paradigm for ASD. Four pretrained speech models have been
fine-tuned for ASD~\cite{han2024robust}. AnoPatch employs the pretrained
audio model BEATs~\cite{chen2023beats}, which achieves better consistency
with the ASD task~\cite{jiang2024anopatch}. Low-rank adaptation
(LoRA)~\cite{hu2022lora} replaces full fine-tuning to better adapt
pretrained models to ASD~\cite{zheng2024lowrankasd}, and combining outputs
from several encoder layers with multiple attention queries pools
information across frequency bands~\cite{jiang2025frequencypooling}. GenRep
keeps the encoder frozen and adds references for target-domain scoring by
mixing target-domain embeddings with nearby source-domain
embeddings~\cite{saengthong2025generic}. Most recently, the top systems of
the DCASE 2025 and 2026 challenges both build on EAT~\cite{chen2024eat}.
The former uses it as the feature extraction
backbone~\cite{wang2025myps}, and the latter adds noise-aware
self-supervised learning on simulated two-channel recordings to detect
anomalies in a denoised feature space~\cite{fujimura2026merl}. These
approaches primarily improve how detectors represent or score machine
sounds. \textsc{SynthASD} complements them by generating additional
normal training samples for specified machine--attribute conditions.

\subsection{Generation of Synthetic Training Data}

Conventional ASD augmentation perturbs existing recordings through mixing,
pitch or speed changes, and background-noise addition. Mixing source- and
target-domain recordings provides additional training data for a
target-domain inlier model~\cite{fujimura2023flow}, and feature-space
augmentation masks time steps or frequency channels, as in SpecAugment for
speech recognition~\cite{park2019specaugment}. These transformations
produce variants of observed recordings, so the variation they add is
bounded by the recordings available for each condition. Generators can
produce new samples from a machine label even when few recordings carry
that label.

Conditional generators fall into two groups by the representation they
produce. Text-to-audio generators synthesize waveforms that match a
description. AudioLDM uses latent diffusion conditioned on embeddings
shared by audio and language~\cite{liu2023audioldm}. Flow matching trains
a continuous vector field that transports samples from a simple noise
distribution to the data distribution without requiring the stochastic
reverse process used by conventional diffusion
models~\cite{lipman2023flow}, and TangoFlux applies it to text-to-audio
generation with preference optimization based on audio--text
alignment~\cite{hung2024tangoflux}. Image generators can instead produce
spectrograms directly, treating them as single-channel images. Diffusion
Transformers (DiTs) operate on patches of a latent image
representation~\cite{peebles2023dit}, and Just image Transformers (JiT)
directly predict clean data from noisy inputs with a Transformer
backbone~\cite{li2025jit}.

Generated machine sounds have served two purposes in ASD. For evaluation,
synthetic fault sounds allow detectors to be compared when real fault
recordings are scarce. MIMII-Gen synthesizes anomalous machine sounds with
a latent diffusion model conditioned on captions derived from
metadata~\cite{purohit2024mimiigen}, and MIMII-Agent applies
machine-specific audio transformations to normal recordings according to
textual fault descriptions~\cite{purohit2025mimiiagent}. For training,
generated sounds supplement the data used to fit or tune the detector. Metadata-assisted
audio generation fine-tunes AudioLDM on captions built from machine
metadata and uses the generated normal and anomalous sounds to set a
detector hyperparameter~\cite{zhang2024metadataasd}. Adaptive diffusion augmentation has
been combined with sub-center modeling to learn embeddings when some
machine attributes are unavailable~\cite{yin2025diffusion}. Another
approach adapts Tango to generate normal machine sounds and perturbs normal
representations to create synthetic anomalies~\cite{kim2025normalsynthesis}.
The AudioLDM- and Tango-based methods generate waveforms with
text-to-audio models, whereas \textsc{SynthASD}
adapts JiT~\cite{li2025jit} to generate filter-bank features, the spectrogram representation
used by the detector, conditioned directly on machine--attribute labels
rather than on text (Section~\ref{sec:feature_generator}).

RefGEN is the closest precursor to the present work~\cite{liang2026refgen}. It
uses a real normal recording as a reference, interpolates its latent
representation with Gaussian noise, and conditions TangoFlux to generate a new
sample. Compared with text-only conditioning, the reference carries detailed
machine timbre and operating context. A BEATs attribute classifier then
selects samples whose predicted attribute matches the requested condition.
On DCASE 2023, selecting label-matched samples improved the overall H-mean
over using the full candidate pool. This leaves open whether a detector would also benefit
from samples selected to represent different sounds within each condition.

\subsection{Selection of Synthetic Training Data}

Precision and recall for generative models distinguish how well generated
samples fit the data distribution from how much of it they
cover~\cite{simon2019precision}. Work on image recognition has acted on
both properties when selecting synthetic training data. One approach
diversifies prompts and uses image--text similarity to select generated
images for training~\cite{he2023synthetic}. Another guides generation with
distances to real exemplars to improve coverage and evaluates the resulting
images by training classifiers on them~\cite{dallasen2025chamfer}. The
label matching used in RefGEN addresses fit but not coverage.
\textsc{SynthASD} studies both properties through two
selection methods: classifier-based selection checks whether a candidate
matches its requested condition, and clustering-based selection keeps
candidates that cover different sounds within that condition.

%% file: sections/03_method.tex
\section{Proposed Framework}
\label{sec:method}

\subsection{Overview}
\label{sec:overview}

\textsc{SynthASD} augments the real normal training samples with
selected synthetic samples (Fig.~\ref{fig:overview}). It consists of
three steps, none of which uses test audio, test labels, or
representations derived from the test set.

\emph{Generation.} A conditional flow-matching generator, trained on the
normal training recordings and their condition labels, generates a pool
of candidate filter-bank features for each condition
(Section~\ref{sec:feature_generator}).

\emph{Selection.} Because some candidates may not match the requested
condition and many may be acoustically similar, at most $K$ candidates
per condition are selected for training. Classifier-based selection keeps
candidates whose predicted label matches the requested condition
(Section~\ref{sec:classifier_selection}). Clustering-based selection keeps
representatives of different regions of a condition's candidates in an
embedding space and can be applied to either the full pool or the
label-matched subset (Section~\ref{sec:clustering_selection}).

\emph{Detector training.} The detector is trained on the real samples
together with the selected synthetic samples
(Section~\ref{sec:detector_training}).

\subsection{Conditional Feature Generation}
\label{sec:feature_generator}

The detector takes log Mel filter-bank features as
input~\cite{chen2023beats}. The extractor $F$ divides a waveform into
short overlapping frames, passes the power spectrum of each frame through
a bank of triangular filters spaced on the Mel scale, and takes the
logarithm of each filter output, giving a matrix with $B$ frequency bins
and $T$ frames. We generate these features directly, so that the outputs
can be used as training samples without reconstructing waveforms, unlike
the waveform-level generators discussed in
Section~\ref{sec:introduction}. As the generator, we use
JiT~\cite{li2025jit}, a flow-matching model~\cite{lipman2023flow}. For a
clean sample $x$, Gaussian noise
$\epsilon$ of the same shape, and a time $t\in[0,1]$, it defines a
straight path from noise at $t=0$ to data at
$t=1$~\cite{li2025jit},
\begin{equation}
 z_t=tx+(1-t)\epsilon,
 \label{eq:generator_interpolation}
\end{equation}
whose velocity is $v=dz_t/dt=x-\epsilon$. A network can be trained to
predict $x$, $\epsilon$, or $v$ from $z_t$ and $t$. For $0<t<1$, any
one of these three quantities uniquely determines the other two given
$z_t$ and $t$~\cite{li2025jit}. If the
network outputs a clean-data estimate $x_\theta=\mathrm{net}_\theta(z_t,t)$, for example, the
corresponding noise and velocity estimates are
\begin{equation}
 \epsilon_\theta=\frac{z_t-tx_\theta}{1-t},\qquad
 v_\theta=\frac{x_\theta-z_t}{1-t}.
 \label{eq:jit_conversion}
\end{equation}
Samples are generated by integrating the estimated velocity from $t=0$ to
$t=1$ with an ODE solver~\cite{li2025jit}.

JiT argues that the choice of prediction target matters when each input
token is high-dimensional~\cite{li2025jit}. Under the manifold assumption,
clean data lie near a low-dimensional manifold, whereas $\epsilon$ and
$v$ contain noise and spread over the full space~\cite{li2025jit}. Predicting $x$ therefore
requires the network to model only the data manifold, whereas predicting
$\epsilon$ or $v$ requires it to reproduce high-dimensional noise. The
experiments in JiT confirm that, with high-dimensional tokens, noise and
velocity prediction fail whereas clean-data prediction remains
effective~\cite{li2025jit}.
With this choice, a plain Transformer with large patches generates images
directly from pixels, without the pretrained tokenizer of latent
diffusion models, additional pre-training, or auxiliary
losses~\cite{li2025jit}.

These properties suit our setting. Because JiT generates directly in the
input space, it can be trained on the filter-bank features themselves.
With the $16\times16$ patches used in our experiments, each token of the
single-channel feature matrix has 256 dimensions. We therefore follow
JiT~\cite{li2025jit} and predict clean features.

The generator is trained on the normal training recordings
$\mathcal{D}_{\mathrm{train}}=\{(s_i,c_i)\}_{i=1}^{n}$, where $c_i$ is
the condition label of recording $s_i$. The condition label encodes the
machine type $m$ and the attribute description $a$ of the recording. The
machine type is part of the label because the same attribute name can have
different meanings for different machines. For machines whose attributes
are withheld, $a$ is a fixed missing-attribute label, so their labels
distinguish only the machine type. Let $\mathcal{Y}$ denote the finite set
of condition labels. The generator is conditioned on a requested label
$c\in\mathcal{Y}$ and uses neither section nor domain as an input.
Let $X\in\mathbb{R}^{B\times T}$ be a filter-bank matrix, and let $x=(X-\mu_X)/\sigma_X$ be its standardized form using
statistics from normal training recordings; $x$ is the clean sample
in~\eqref{eq:generator_interpolation}. The Transformer $\mathrm{net}_\theta$ predicts
the clean features $x_\theta=\mathrm{net}_\theta(z_t,t,c)$ from nonoverlapping
time--frequency patches. As in JiT~\cite{li2025jit}, time and label
embeddings modulate the Transformer blocks, and label tokens provide
additional conditioning. Labels are
randomly replaced by a null label during training to support classifier-free
guidance.

Following JiT~\cite{li2025jit}, the loss is computed on velocities: the predicted velocity $v_\theta$ is obtained
from $x_\theta$ by~\eqref{eq:jit_conversion} and compared with the
target velocity $v=x-\epsilon$,
\begin{equation}
 \mathcal{L}=\mathbb{E}_{t,x,\epsilon}\,\|v_\theta-v\|^2.
 \label{eq:generator_loss}
\end{equation}
As in JiT, the denominator $1-t$ is clipped from below whenever it is used
for division, to avoid division by zero near $t=1$~\cite{li2025jit}.

To generate a candidate, we start from Gaussian noise at $t=0$ and
integrate the predicted velocity to $t=1$ with an ODE solver using a fixed
number of steps. At each step, the conditional and null-label velocities
are combined as $v_{\mathrm{null}}+w(t)(v_c-v_{\mathrm{null}})$, where
$w(t)$ is the guidance scale within a fixed time interval and equals one
outside it. The final state $z_1$ is mapped back to filter-bank units by
$\sigma_X z_1+\mu_X$. We denote this procedure, from noise and label
to a filter-bank matrix, by $G_{\theta}$. For condition $c$, we draw $N_c$
independent noise tensors $\epsilon_{c,j}$ and generate one candidate from
each,
\begin{equation}
 X^{\mathrm{syn}}_{c,j}=G_{\theta}(\epsilon_{c,j},c),
 \qquad j=1,\ldots,N_c.
 \label{eq:generation}
\end{equation}
The candidate index set is $\mathcal{P}_c=\{1,\ldots,N_c\}$.
Each output $X^{\mathrm{syn}}_{c,j}\in\mathbb{R}^{B\times T}$ has $B$ filter-bank
bins and $T$ frames.
The generator checkpoint is fixed while comparing selection methods, so
every method operates on the same generated candidates. The outputs are
feature matrices used directly by the detector; we do not reconstruct
waveforms or evaluate perceptual quality.

\subsection{Classifier-Based Selection}
\label{sec:classifier_selection}

Classifier-based selection compares the predicted machine--attribute label
of each candidate with the label requested from the generator. We train an
independent classifier $C$ on features of real normal recordings to predict
this joint label. For each candidate, the classifier takes the central crop
with the normalization used in classifier training. Let $\pi_q(X)$ denote
its softmax probability for label $q\in\mathcal{Y}$, with
$\sum_{q\in\mathcal{Y}}\pi_q(X)=1$. The predicted label is
$\widehat c(X)=\arg\max_{q\in\mathcal{Y}}\pi_q(X)$. The candidates whose
predicted label equals the requested label $c$ form the label-matched set
\begin{equation}
 \mathcal{A}_c=\{j\in\mathcal{P}_c:
          \widehat c(X^{\mathrm{syn}}_{c,j})=c\}.
 \label{eq:classifier_gate}
\end{equation}
From $\mathcal{A}_c$, we randomly select $q_c=\min(K,|\mathcal{A}_c|)$
distinct candidates with equal probability and denote their index set by
$\mathcal{S}^{\mathrm{cls}}_c$. No probability threshold is applied, so
every matched candidate has the same chance of selection regardless of its
target-class probability. When fewer than $K$ candidates match, all matches
are kept, and a condition with no match contributes no synthetic samples.
A fixed per-condition seed makes the draw reproducible. We report both the
number of covered conditions and the number of selected samples.

\subsection{Clustering-Based Selection}
\label{sec:clustering_selection}

Classifier-based selection checks whether a candidate agrees with its
condition, but candidates with the same predicted label can still have
nearly identical spectra. Clustering-based selection instead keeps
samples that represent different regions of a condition's candidate
pool. To compare candidates, we use a frozen BEATs
encoder~\cite{chen2023beats} and mean-pool the features of each central
crop. Let $E$ denote
this mapping. Each candidate has a nonzero embedding, normalized as
$\mathbf{u}_{c,j}=E(X^{\mathrm{syn}}_{c,j})/\|E(X^{\mathrm{syn}}_{c,j})\|_2$.
We use $\mathbf{u}_{c,j}$ only to select training samples. The detector encoder
$f_{\psi}$ computes its own embedding $\mathbf{h}$ for anomaly scoring
(Section~\ref{sec:detector_training}).
For an eligible index set $\mathcal{R}_c\subseteq\mathcal{P}_c$ with
$|\mathcal{R}_c|\geq K$, K-means seeks to minimize
$\sum_{k=1}^{K}\sum_{j\in\mathcal{C}_{c,k}}
\|\mathbf{u}_{c,j}-\boldsymbol{\mu}_{c,k}\|_2^2$.
Its nonempty clusters $\{\mathcal{C}_{c,k}\}_{k=1}^{K}$ form a disjoint
partition of $\mathcal{R}_c$, and each center is the arithmetic mean of its
members. The actual candidate nearest each center is retained:
\begin{equation}
 j_{c,k}^*=\arg\min_{j\in\mathcal{C}_{c,k}}
       \|\mathbf{u}_{c,j}-\boldsymbol{\mu}_{c,k}\|_2^2,
 \quad k=1,\ldots,K.
 \label{eq:cluster_representative}
\end{equation}
The selected index set is $\mathcal{S}^{\mathrm{km}}_c(\mathcal{R}_c)
=\{j_{c,k}^*:k=1,\ldots,K\}$. Normalized inputs are clustered with ordinary
Euclidean K-means; cluster centers are not renormalized.

We apply clustering to either the full pool ($\mathcal{R}_c=\mathcal{P}_c$)
or the label-matched subset ($\mathcal{R}_c=\mathcal{A}_c$). From the
full pool we select one sample per cluster. We use the same rule on the
label-matched subset when it contains more than $K$ candidates and select
all matches otherwise. Representatives can still be acoustic outliers
relative to real recordings because the rule imposes no maximum distance
to a real recording. The K-means initialization is fixed for reproducibility.

\subsection{Detector Training}
\label{sec:detector_training}

Let $\mathcal{S}_c$ be the index set selected for condition $c$ by one of
the selection methods above. The synthetic training set collects the
selected candidates of all conditions together with their requested labels,
\begin{equation}
 \mathcal{D}_{\mathrm{syn}}
 = \bigl\{(X^{\mathrm{syn}}_{c,j},c)\bigr\}_{c\in\mathcal{Y},\,j\in\mathcal{S}_c}.
 \label{eq:selected_collection}
\end{equation}
Each synthetic sample carries only the condition label requested from the
generator. We pair each real feature matrix $F(s_i)$ with its
condition label $c_i$ to form the real training set
$\mathcal{D}_{\mathrm{real}}=\{(F(s_i),c_i)\}_{i=1}^{n}$.
The detector encoder is trained on the union of the real and synthetic
training sets,
\begin{equation}
    \mathcal{D}_{\mathrm{aug}}
    = \mathcal{D}_{\mathrm{real}}\cup\mathcal{D}_{\mathrm{syn}},
    \label{eq:augmented_set}
\end{equation}
where each real recording and each selected synthetic candidate counts as
one sample.

The encoder $f_{\psi}$ maps the features of a recording $s$ to an
embedding $\mathbf{h}=f_{\psi}(F(s))$. It is trained to classify the
condition labels $c$ of its training samples, so that samples of
different conditions are separated in the embedding space. After
training, the embeddings of the real normal training recordings form the
reference bank; synthetic samples are used only to train the encoder and
are not added to the bank. The detector scores a recording by comparing
its embedding with the bank, and a larger anomaly score $A_{\psi}(s)$
indicates a greater distance from the bank; Section~\ref{sec:experiments}
gives the scoring rule.

Detectors trained with different selection methods differ only in
$\mathcal{D}_{\mathrm{syn}}$; they share the encoder initialization,
objective, training budget, and scoring rule. Differences in their results
therefore reflect which samples enter training.

%% file: sections/04_experiments.tex
\section{Experimental Setup}
\label{sec:experiments}

\subsection{Datasets}

We evaluate SynthASD on the development, additional-training, and
evaluation portions of DCASE Task~2 from 2023 to
2025~\cite{dohi2023dcase,nishida2024dcase,nishida2025dcase}
(Table~\ref{tab:data_scope}). Each year has two disjoint sets of machine
types, development (Dev) and evaluation (Eval), with one section per
machine type. Each section provides 990 source-domain and ten target-domain
normal training recordings and 200 test recordings. Normal recordings from the
development and additional-training sets form the training data, and the
Dev and Eval test recordings are used to evaluate detection. All recordings
are single-channel. Recordings last 10~s in 2023 and 2024. In 2025,
training recordings in both the development and additional-training sets
last 10 or 12~s. Each section in these two sets also provides 100
supplementary recordings containing either clean normal machine sounds
or background noise only~\cite{dcase2025additional,dcase2025evaluation}.
Because the machine types, attribute labels, and available training data
differ between years (Table~\ref{tab:data_scope}), we apply SynthASD to
each year separately: the generator, candidate pool, selection, and
detector are built from that year's normal training recordings only, and
detection is evaluated on the same year's test recordings.
Machine--attribute conditions are therefore defined within a year, and an
attribute name that appears in several years is treated as a different
condition in each.

\begin{table*}[!t]
    \caption{Datasets and generation budgets by year. Recording counts precede segmentation.}
    \label{tab:data_scope}
    \centering
    \small
    \begin{tabular}{lccc}
        \toprule
        Quantity & DCASE 2023 & DCASE 2024 & DCASE 2025 \\
        \midrule
        Machine types (Dev / Eval) & 7 / 7 & 7 / 9 & 7 / 8 \\
        Normal training recordings & 14,000 & 16,000 & 15,000 \\
        Supplementary recordings available & 0 & 0 & 1,500 \\
        Test recordings (Dev + Eval) & 2,800 & 3,200 & 3,000 \\
        Machine--attribute conditions & 167 & 141 & 172 \\
        \midrule
        Primary JiT training (epochs) & 1,200 & 1,200 & 1,200 \\
        Primary candidates per condition & 500 & 500 & 500 \\
        Primary pool size & 83,500 & 70,500 & 86,000 \\
        Full pool, samples selected per condition & 20 & 20 & 20 \\
        \bottomrule
    \end{tabular}
\end{table*}

\subsection{Synthetic-Data Construction}
\label{sec:annual_protocols}

For each year, we train a JiT on the normal training recordings and
generate 500 filter-bank candidates of 1,024 frames and 128 frequency bins
for each machine--attribute condition (Table~\ref{tab:data_scope}). All
three years use the same generator configuration and inference settings:
candidates are generated from the final exponential-moving-average weights
of the generator with a 50-step Heun solver and a guidance scale of 2
applied for $t\in[0.1,1]$, and the denominator $1-t$ is clipped at 0.05. From
the full pool, each selection method keeps 20 candidates per condition,
which yields 3,340 samples in 2023, 2,820 in 2024, and 3,440 in 2025.
Selection from the label-matched subset keeps up to 20 candidates per
condition, depending on how many candidates have matching predictions. For
visualization (Section~\ref{sec:visualization}), we also generate an
additional DCASE 2023 pool with the same budget and quota.

\subsection{Training Regimes}

We first ask whether generated samples help the detector learn from
real recordings. We train on real recordings alone, on 20 randomly
drawn candidates per condition alone, and on their union. The two
regimes that use synthetic data share the same random draw from the
full pool. We also evaluate frozen BEATs once without detector training.
In all regimes, including synthetic-only training, the reference bank
contains only real normal recordings.

We then vary how we select the samples added to the real recordings.
Within each condition, we either use the full pool or restrict it to
label matches. From each of these sets we select candidates at random
or by clustering. Comparing the two rules within a pool holds the
number of samples per condition fixed. Restricting the pool can change
both which candidates are eligible and how many enter training.
Each regime uses one fixed selection across three detector training
runs, so these runs capture variation in detector training only.

\subsection{Detector Configuration}

Each trained detector starts from BEATs iter3 and uses 24-query attention
pooling, a 256-dimensional embedding, and ArcFace~\cite{deng2019arcface}
with margin 0.1. Inputs are five-second crops of 498 frames and 128
filter-bank bins, computed with a 25~ms window and a 10~ms shift; synthetic samples are cropped to the same size and
shuffled together with the real samples. We use AdamW with a peak learning
rate of $10^{-4}$, 250 warmup updates, and a cosine schedule. A batch size
of 64 with gradient accumulation over eight microsteps gives 2,500
optimizer updates in 20,000 microsteps. Time and frequency masking each use
a mask parameter of 80, and speed perturbation and time stretching are
disabled. The reference bank of every detector contains the same real
normal training recordings of the year. We average segment embeddings
within a recording and score each test recording by its cosine distance to
the nearest normalized reference, taking the smaller of the source- and
target-domain distances.

\subsection{Evaluation Metrics}
\label{sec:metric_aggregation}

We use the DCASE Task~2
metrics~\cite{dohi2023dcase,nishida2024dcase,nishida2025dcase}.
For each machine type $m$, we
compute the area under the receiver operating characteristic curve (AUC)
in the source and target domains, $a_{\mathrm{src},m}$ and
$a_{\mathrm{tgt},m}$, and the partial AUC $p_m$ over false-positive rates
from 0 to 0.1. The machine score is their harmonic mean,
\begin{equation}
 h_{m}=\frac{3}{a_{\mathrm{src},m}^{-1}+a_{\mathrm{tgt},m}^{-1}+p_{m}^{-1}}.
 \label{eq:machine_hmean}
\end{equation}
The Dev and Eval scores are the harmonic means of $h_m$ over the machine
types in each split, and the overall score (All) is the harmonic mean of
the two,
\begin{equation}
 h_{\mathrm{All}}=\frac{2}{h_{\mathrm{Dev}}^{-1}+h_{\mathrm{Eval}}^{-1}}.
 \label{eq:all_hmean}
\end{equation}
We compute scores for each run before averaging across runs.

\subsection{Comparison Systems}

\input{sections/tables/training_regimes}

We also compare SynthASD with published systems on the same annual machine
sets, including the top-ranked systems of each year's challenge. Labels
such as ``2025 No.1'' give the team's place in that year's
challenge~\cite{dohi2023dcase,nishida2024dcase,nishida2025dcase}.

%% file: sections/tables/training_regimes.tex
\begin{table*}[!t]
\caption{Ablation of synthetic data augmentation and selection on DCASE 2023--2025}
\label{tab:training_regimes}
\centering\scriptsize
\setlength{\tabcolsep}{2.5pt}
\renewcommand{\arraystretch}{1.15}
\begin{tabular}{@{}l@{\hspace{5pt}}ccc@{\hspace{6pt}}ccc@{\hspace{6pt}}ccc@{}}
\toprule
 & \multicolumn{3}{c}{DCASE 2023} & \multicolumn{3}{c}{DCASE 2024} & \multicolumn{3}{c}{DCASE 2025} \\
\cmidrule(lr){2-4}\cmidrule(lr){5-7}\cmidrule(lr){8-10}
Method & Dev & Eval & All & Dev & Eval & All & Dev & Eval & All \\
\midrule
Frozen BEATs & $59.94$ & $67.29$ & $63.40$ & $55.28$ & $57.76$ & $56.49$ & $58.80$ & $57.93$ & $58.36$ \\
Real only & $67.10$ & $75.57$ & $71.08$ & $63.40$ & $65.48$ & $64.42$ & $63.26$ & $61.24$ & $62.23$ \\
Synthetic only & $61.87$ & $68.69$ & $65.10$ & $60.05$ & $61.59$ & $60.81$ & $59.69$ & $58.58$ & $59.13$ \\
Real + random & $67.55$ & $76.38$ & $71.69$ & $63.56$ & $65.76$ & $64.64$ & $63.82$ & $61.53$ & $62.65$ \\
Real + clustering & $67.86$ & $76.48$ & $71.91$ & $63.65$ & $65.89$ & $64.75$ & $63.50$ & $61.33$ & $62.39$ \\
Real + classification & $66.68$ & $76.27$ & $71.15$ & $63.58$ & $65.87$ & $64.70$ & $62.77$ & $61.11$ & $61.93$ \\
Real + class. $\to$ cluster & $66.16$ & $76.48$ & $70.94$ & $62.91$ & $65.38$ & $64.12$ & $62.92$ & $61.18$ & $62.04$ \\
\bottomrule
\end{tabular}
\par\vspace{3pt}
\begin{minipage}{0.97\textwidth}\footnotesize
Scores are H-means (\%). The first two augmentation rows use the full candidate pool.
The last two use the label-matched subset. Within each pair, the first row uses random sampling and the second uses clustering.
Each trained row reports three-run means. Frozen BEATs is evaluated once.
\end{minipage}
\end{table*}

%% file: sections/05_results.tex
\section{Results and Analysis}
\label{sec:results}

\subsection{Effect of Synthetic Augmentation}
\label{sec:primary_results}

For each condition, we select 20 synthetic samples from the full
candidate pool using either random sampling or clustering and train
the detector on the combined real and synthetic data. Compared with
training on real data alone, both augmentation strategies improve
the H-mean on the development and evaluation sets across all three
years (Table~\ref{tab:training_regimes}). With clustering, All rises from 71.08 to
71.91 in 2023, from 64.42 to 64.75 in 2024, and from 62.23 to 62.39
in 2025. Random sampling also improves All in
every year. Yet when the detector trains on these random samples
alone, it scores above frozen BEATs and below real-only training
in each year. The generated samples appear to carry information
useful for distinguishing conditions, but the smaller synthetic
training set alone does not match the performance obtained with
real recordings.

Why might the same synthetic samples be useful alongside real
recordings? Consider a condition represented by a single recording,
as is the case for 37 conditions in DCASE 2023. Every real crop
for that label comes from the same recording. A feature specific
to that recording, such as a persistent background sound, may then
help predict the label even if it is unrelated to the machine's
operation. Adding 20 examples with the same label could reduce the
encoder's reliance on that feature if the generated examples vary
the background while preserving the machine sound. A normal test
recording with unfamiliar background noise could then lie closer
to a real reference in the learned embedding space. This distinction
matters because synthetic samples affect the encoder during training
but never serve as additional neighbors at test time.

The quota also gives rare conditions greater weight in training.
The 37 single-recording conditions account for just 0.26\% of the
real recordings but receive 740 of the 3,340 synthetic samples in
2023. Both full-pool selection rules make this same change to the
label distribution. Their common gains are therefore consistent with
both increased exposure to rare labels and greater variation within
labels. The aggregate scores cannot separate these effects.

\begin{figure*}[!t]
 \centering
 \includegraphics[width=.95\textwidth]{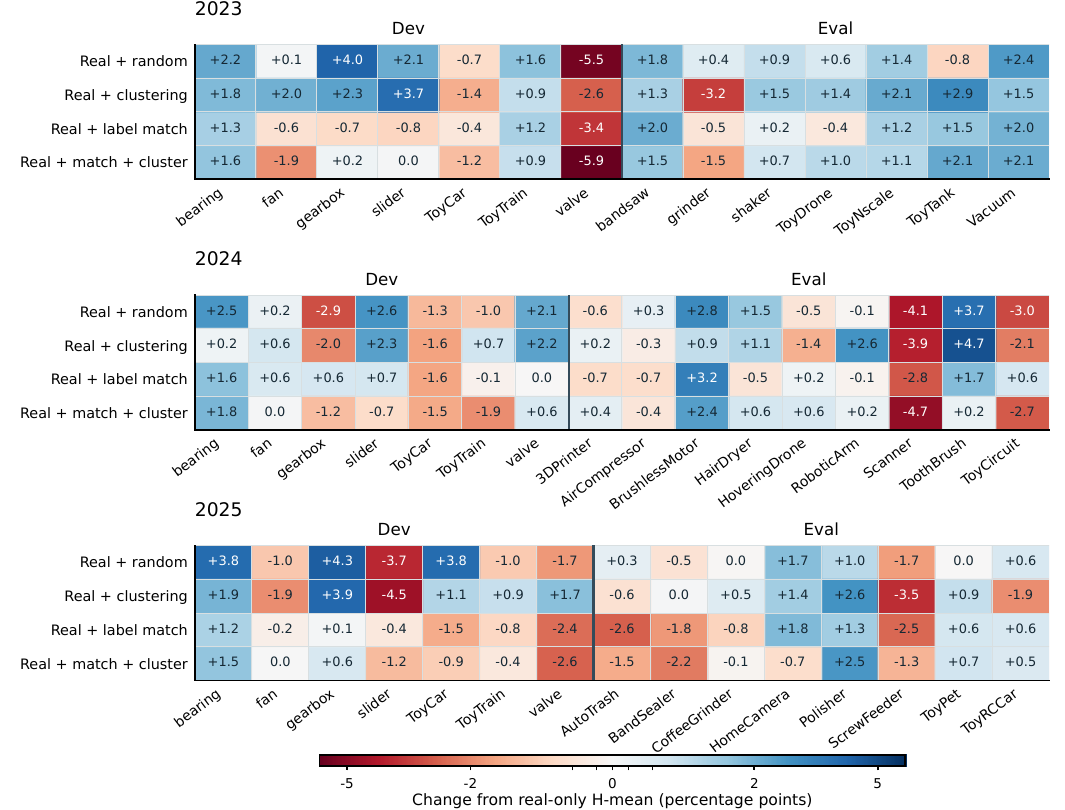}
 \caption{Change in per-machine H-mean relative to real-only training
 (percentage points). Each cell compares three-run means.
 The last two rows show random sampling and clustering, respectively,
 among samples whose predicted label matches the conditioning label.
 The vertical rule separates
 Dev and Eval machines. All panels share a symmetric inverse-hyperbolic-sine
 color scale centered at zero.}
 \label{fig:machine_gains}
\end{figure*}

\subsection{Variation Across Machine Types}

The small aggregate gains in 2024 and 2025 conceal changes of several
points in opposite directions (Fig.~\ref{fig:machine_gains}). In 2024,
for example, full-pool clustering raises Eval by 0.41 points. Within
that split, ToothBrush gains 4.7 points while Scanner loses 3.9.
Random sampling produces a similar contrast ($+3.7$ and $-4.1$).
Switching the selection rule thus leaves the direction of both
changes intact.

Even for a single machine type, the effect can reverse across years.
With random sampling and clustering, respectively, Slider gains 2.6
and 2.3 points in 2024 but loses 3.7 and 4.5 points in 2025. In both
years its attributes are withheld, so all 1,000 recordings share
one label and Slider receives just 20 synthetic samples. This case
illustrates a limitation of allocating samples by label. When a
label covers several operating conditions, generating more examples
of that label may mostly reproduce the common conditions. A rare
condition can then remain poorly represented even when the quota
is filled. The scores do not reveal which operating conditions the
generator reproduced in either year.

Other machines respond differently to the choice of candidates even
at the same quota. In 2025, switching from random sampling to
clustering changes the gain on Valve from $-1.7$ to $+1.7$ points
and on ToyRCCar from $+0.6$ to $-1.9$. Both rules allocate the same
number of samples to every label, so differences in the allocation
cannot explain these reversals. This motivates comparing the two
rules separately within each candidate pool.

\subsection{Comparison of Selection Methods}

At 20 samples per condition from the full pool, replacing random
sampling with clustering raises All from 71.69 to 71.91 in 2023
and from 64.64 to 64.75 in 2024, but lowers it from 62.65 to 62.39
in 2025 (Table~\ref{tab:training_regimes}). Thus, of the 0.83-point
gain over real-only training in 2023, random sampling already yields
0.61 points. The benefit of adding synthetic data is more consistent
across years than the additional benefit of clustering.

The two rules differ in how they represent common and rare acoustic
patterns. A random draw tends to preserve their proportions in the
pool. If a pattern occurs in only a few candidates, a draw of 20
may miss it entirely. Clustering retains an example whenever those
candidates form a separate cluster. This can help if the pattern
captures a normal variation missing from the real recordings. If it
arises from a generation error, however, clustering can give that
error disproportionate weight. This trade-off offers one explanation
for the mixed results across machines.

Restricting the pool to label matches reverses the ordering of the
two rules in every year. At equal counts within this subset, clustering
changes All relative to random sampling by $-0.21$, $-0.58$, and
$+0.11$ points. The distinction between the rules matters only for
conditions with more than 20 matches. For every other condition,
both rules take exactly the same candidates. Clustering can redistribute
the selections among the remaining acoustic patterns, but it cannot
recover patterns excluded by the classifier.

The effect of label matching also differs between splits. In 2023,
clustering with and without label matching yields the same mean Eval
to two decimals (76.48), yet Dev falls from 67.86 to 66.16 with
matching. On Dev, the gains on Fan and Slider disappear, and the loss
on Valve grows from 2.6 to 5.9 points (Fig.~\ref{fig:machine_gains}).
With random sampling, label matching even gives a small increase in
All in 2024 (64.64 to 64.70). To interpret these comparisons, we
next examine how the classifier changes the training set.

\begin{figure*}[!t]
 \centering
 \includegraphics[width=.74\textwidth]{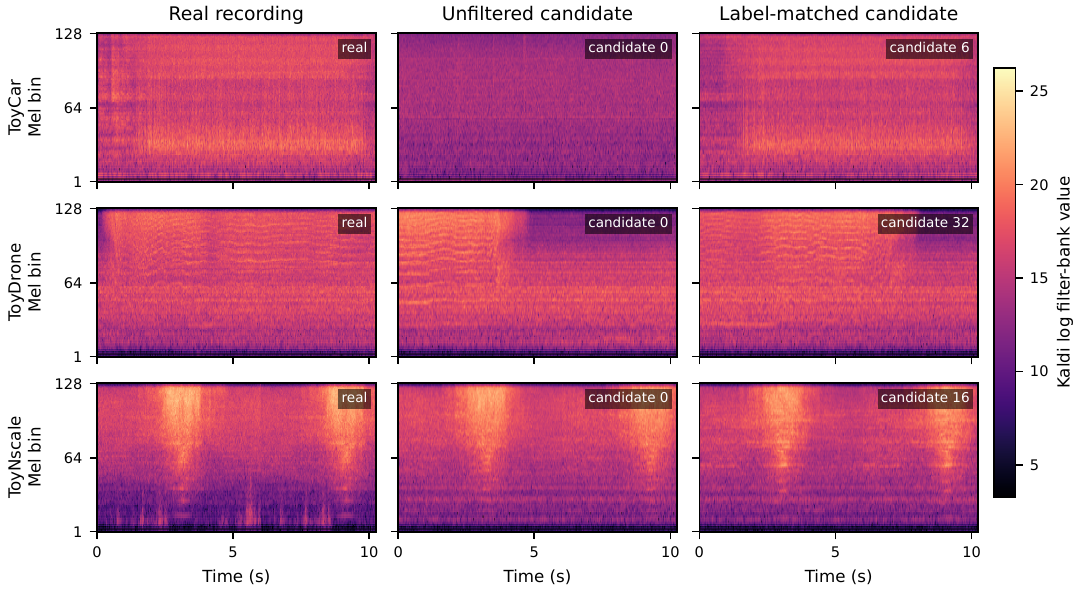}
 \caption{Real and generated log filter-bank features for three DCASE 2023
 machine conditions. Each row shows a real recording, a candidate from
 the full pool, and a label-matched candidate on the same color scale.}
 \label{fig:generated_spectrograms}
\end{figure*}

\begin{figure*}[!t]
 \centering
 \includegraphics[width=.74\textwidth]{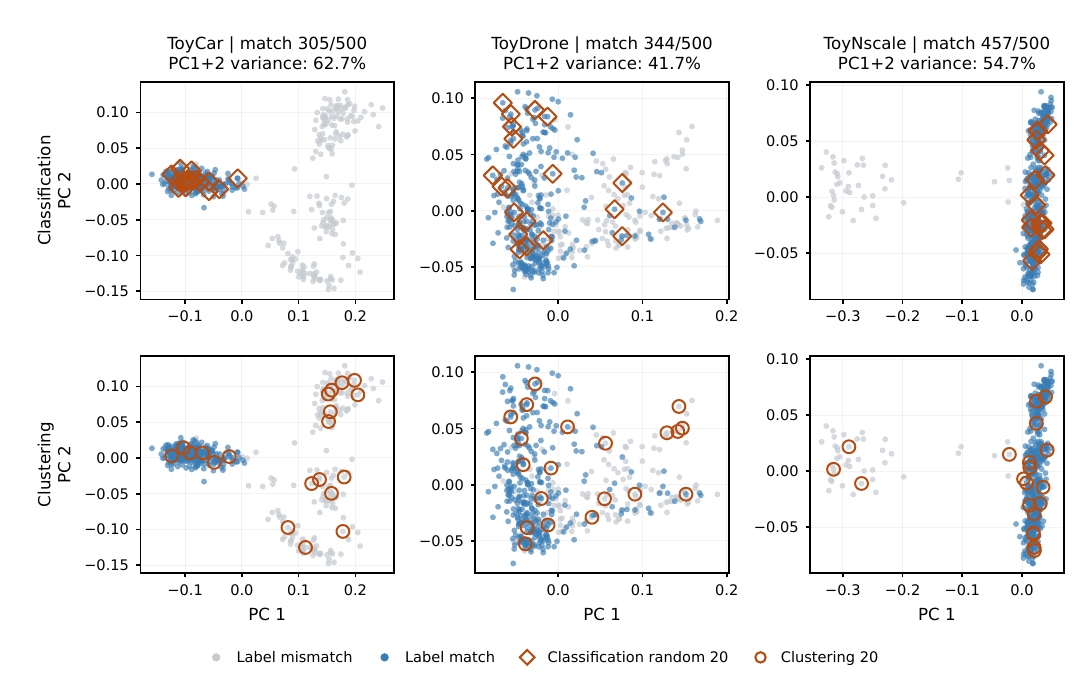}
 \caption{Samples selected for the conditions in
 Fig.~\ref{fig:generated_spectrograms}, projected onto the first two
 principal components of each condition's BEATs embeddings. The classifier
 predicts the conditioning label for blue points and a different label
 for gray points. Diamonds mark random selections from label matches (top), and
 circles mark cluster representatives from the full pool (bottom).}
 \label{fig:selection_pca}
\end{figure*}

\subsection{Coverage of Classifier-Based Selection}
\label{sec:coverage}

\begin{table}[!ht]
\caption{Condition coverage and number of samples selected by label
matching. For condition $c$, $m_c$ of 500 candidates have a top-1
prediction that matches the conditioning label. The quota is 20.}
\label{tab:gate_coverage}
\centering
\footnotesize
\setlength{\tabcolsep}{3pt}
\begin{tabular}{lrrr}
\toprule
 & 2023 & 2024 & 2025 \\
\midrule
No matches ($m_c=0$) & 11 & 42 & 115 \\
Partial quota ($1$--$19$) & 17 & 27 & 2 \\
Full quota ($m_c\geq20$) & 139 & 72 & 55 \\
Selected samples & 2,859 & 1,502 & 1,119 \\
Full-pool quota & 3,340 & 2,820 & 3,440 \\
Quota filled (\%) & 85.6 & 53.3 & 32.5 \\
\bottomrule
\end{tabular}
\end{table}

\input{sections/tables/annual_systems}

Label matching can leave a condition with too few samples or exclude
it from augmentation altogether. These two outcomes have different
implications for the quota. In 2023, 17 conditions contribute between
one and 19 samples and 11 contribute none
(Table~\ref{tab:gate_coverage}). By 2025, 55 of the 57 conditions
with any matches already supply all 20 samples. The other 115
conditions have no matches among 500 candidates each. They account
for 2,300 of the 2,321 missing samples (99.1\%). Changing the quota
can alter the counts for covered conditions, but no positive quota
can extend coverage to these 115 conditions with the same predictions.

The reliability of label matching is hardest to assess for the
conditions that motivate augmentation. On DCASE 2023, the classifier
trained on 12,634 real recordings achieves 94.14\% accuracy on 1,366
real validation recordings. Giving equal weight to each of the 130
represented conditions reduces this figure to 87.11\%. All 37
single-recording conditions are absent from validation. For these
conditions, a mismatch could reflect either a poorly generated sample
or a classifier that has difficulty recognizing that condition.
The real-data accuracy cannot distinguish these explanations.

Larger shortfalls do not consistently predict larger detection losses.
With random sampling, label matching lowers All in 2023 at 85.6\%
of the quota but slightly raises it in 2024 at 53.3\%. With clustering,
the full pool's advantage falls from 0.97 to 0.35 points between
2023 and 2025 as the shortfall grows. The quota measures how many
samples enter training. It says little about whether those samples
repeat the same acoustic pattern, a distinction we examine next.

\subsection{Visualizing Generation and Selection}
\label{sec:visualization}

Even when both methods fill the quota, the classifier can change which
parts of a condition's candidate pool are available for selection.
We examine three conditions from the additional DCASE 2023 pool.
ToyCar, ToyDrone, and ToyNscale have 305, 344, and 457 matches out of
500 candidates, respectively. Each therefore supplies 20 samples under
either method shown in Fig.~\ref{fig:selection_pca}.

ToyCar illustrates why agreement with the classifier can be useful.
In Fig.~\ref{fig:generated_spectrograms}, the real recording and the
label-matched candidate share a high-energy band around Mel bins
30--45. The candidate assigned a different label lacks this band.
In the projection in Fig.~\ref{fig:selection_pca}, most ToyCar matches
lie in a compact group. Several other groups consist almost entirely
of mismatches. Clustering on the full pool selects representatives
from these groups as well. Under the training rule in
Section~\ref{sec:detector_training}, these candidates would retain
the requested ToyCar condition label despite the disagreement.

The distinction is less pronounced for ToyDrone, where matches and
mismatches overlap in the projection. For ToyNscale, both spectrograms
show the repeated broadband bursts of the real recording, yet a small
group of mismatches lies far from most matches along the first
principal component. Full-pool clustering selects several members of
this group even though 457 of 500 candidates match the requested
label. A high match rate can therefore coexist with a visible
difference between the two selections. The projections explain
41.7--62.7\% of the embedding variance. They illustrate which
candidates the rules retain, but cannot establish whether a distant
group represents a valid normal sound.

\subsection{Comparison with Published Systems}

Tables~\ref{tab:systems_2023}--\ref{tab:systems_2025} compare published
systems with the SynthASD configuration yielding the highest three-run
mean All in each year. This gives full-pool clustering in 2023 and
2024 and full-pool random sampling in 2025. The external systems use
their own training and scoring protocols, so we use the real-only
row in Table~\ref{tab:training_regimes} to quantify the contribution
of augmentation.

On DCASE 2023, SynthASD leads the listed systems on Eval (76.48)
and All (71.91). The real-only detector already scores 75.57 on
Eval, above the strongest external Eval result (74.23 for AnoPatch).
Augmentation adds 0.91 points to this baseline. On Dev, SynthASD
remains 0.79 points behind MSN, which has the highest Dev score.

On DCASE 2024, the gap to the winning challenge system is concentrated
on Dev. SynthASD trails it by 4.17 points on Dev and 0.35 on Eval.
On DCASE 2025, the aggregate scores of SynthASD and the second-ranked
system are close on both splits (63.82 versus 63.74 on Dev and 61.53
versus 61.57 on Eval). Their strengths differ even within Dev.
SynthASD scores 11.02 points higher on Gearbox and 15.80 points
lower on ToyTrain. Similar overall scores can thus conceal substantial
differences for a particular machine type.

%% file: sections/tables/annual_systems.tex
\begin{table*}[!t]
\caption{Detection performance of SynthASD and published systems on DCASE 2023}
\label{tab:systems_2023}
\centering\scriptsize
\setlength{\tabcolsep}{1.5pt}
\renewcommand{\arraystretch}{1.14}
\resizebox{\textwidth}{!}{%
\begin{tabular}{@{}l|*{7}{c}|c|*{7}{c}|c|c@{}}
\toprule
\multirow{2}{*}{Model} & \multicolumn{7}{c|}{Development set} & \multirow{2}{*}{H-mean} & \multicolumn{7}{c|}{Evaluation set} & \multirow{2}{*}{H-mean} & \multirow{2}{*}{All H-mean} \\
\cmidrule(lr){2-8}\cmidrule(lr){10-16}
 & Bearing & Fan & Gearbox & Slider & ToyCar & ToyTrain & Valve &  & Bandsaw & Grinder & Shaker & ToyDrone & ToyNscale & ToyTank & Vacuum &  &  \\
\midrule
AE--MSE~\cite{dohi2023dcase} & $56.67$ & $52.59$ & $57.86$ & $57.18$ & $54.89$ & $54.16$ & $52.33$ & $55.02$ & $54.20$ & $60.75$ & $59.46$ & $61.22$ & $56.07$ & $64.53$ & $59.73$ & $59.25$ & $57.06$ \\
2023 No.1~\cite{jie2023ssl} & $64.41$ & $\mathbf{76.27}$ & $74.78$ & $91.83$ & $51.66$ & $53.17$ & $\mathbf{85.44}$ & $68.11$ & $60.97$ & $65.18$ & $63.50$ & $55.71$ & $84.92$ & $60.72$ & $92.27$ & $66.97$ & $67.54$ \\
2023 No.2~\cite{lv2023pretrained} & $\mathbf{72.39}$ & $62.41$ & $74.41$ & $87.84$ & $59.10$ & $58.67$ & $65.53$ & $67.38$ & $55.47$ & $64.76$ & $70.98$ & $52.89$ & $71.90$ & $70.73$ & $91.48$ & $66.39$ & $66.88$ \\
Han (ICASSP)~\cite{han2024robust} & $57.10$ & $62.76$ & $67.52$ & $79.11$ & $\mathbf{63.47}$ & $57.35$ & $67.79$ & $64.31$ & - & - & - & - & - & - & - & - & - \\
Han (TASLP)~\cite{han2025generalized} & $71.01$ & $57.70$ & $62.65$ & $85.46$ & $57.49$ & $62.85$ & $60.36$ & $64.25$ & $68.15$ & $63.52$ & $85.16$ & $62.96$ & $85.60$ & $70.75$ & $89.93$ & $73.70$ & $68.65$ \\
AnoPatch~\cite{jiang2024anopatch} & $70.43$ & $66.65$ & $58.67$ & $81.88$ & $58.78$ & $\mathbf{67.16}$ & $53.73$ & $64.24$ & $69.71$ & $64.06$ & $80.25$ & $\mathbf{64.49}$ & $85.04$ & $\mathbf{72.60}$ & $92.24$ & $74.23$ & $68.87$ \\
FTE-Net~\cite{zhang2024fte} & $62.76$ & $73.01$ & $\mathbf{75.97}$ & $88.00$ & $53.26$ & $53.56$ & $78.07$ & $67.04$ & $59.81$ & $69.69$ & $82.94$ & $57.31$ & $87.41$ & $67.20$ & $88.31$ & $71.27$ & $69.09$ \\
MSN~\cite{zhang2025msn} & $65.43$ & $67.96$ & $71.74$ & $\mathbf{92.37}$ & $55.06$ & $58.86$ & $83.02$ & $\mathbf{68.65}$ & $57.01$ & $\mathbf{72.12}$ & $79.10$ & $58.43$ & $86.16$ & $65.38$ & $88.33$ & $70.43$ & $69.53$ \\
FeatEx~\cite{wilkinghoff2024featex} & - & - & - & - & - & - & - & $66.95$ & - & - & - & - & - & - & - & $68.52$ & $67.73$ \\
Rescaling (single)~\cite{wilkinghoff2025balance} & - & - & - & - & - & - & - & $68.3$ & - & - & - & - & - & - & - & $67.8$ & $68.05$ \\
\midrule
SynthASD & $68.27$ & $69.77$ & $66.62$ & $87.67$ & $60.93$ & $61.59$ & $66.27$ & $67.86$ & $\mathbf{72.77}$ & $66.40$ & $\mathbf{87.67}$ & $61.13$ & $\mathbf{94.21}$ & $72.51$ & $\mathbf{94.87}$ & $\mathbf{76.48}$ & $\mathbf{71.91}$ \\
\bottomrule
\end{tabular}}
\par\vspace{2pt}
\begin{minipage}{\textwidth}\footnotesize
SynthASD adds cluster representatives from the full candidate pool to the real training data. Its scores are three-run mean H-means (\%). External rows follow their published protocols. Bold marks the highest displayed mean in each column.
\end{minipage}
\end{table*}

\begin{table*}[!t]
\caption{Detection performance of SynthASD and published systems on DCASE 2024}
\label{tab:systems_2024}
\centering\scriptsize
\setlength{\tabcolsep}{1.5pt}
\renewcommand{\arraystretch}{1.14}
\resizebox{\textwidth}{!}{%
\begin{tabular}{@{}l|*{7}{c}|c|*{9}{c}|c|c@{}}
\toprule
\multirow{2}{*}{Model} & \multicolumn{7}{c|}{Development set} & \multirow{2}{*}{H-mean} & \multicolumn{9}{c|}{Evaluation set} & \multirow{2}{*}{H-mean} & \multirow{2}{*}{All H-mean} \\
\cmidrule(lr){2-8}\cmidrule(lr){10-18}
 & Bearing & Fan & Gearbox & Slider & ToyCar & ToyTrain & Valve &  & \shortstack{3D\\Printer} & \shortstack{Air\\Compressor} & \shortstack{Brushless\\Motor} & \shortstack{Hair\\Dryer} & \shortstack{Hovering\\Drone} & \shortstack{Robotic\\Arm} & Scanner & \shortstack{Tooth\\Brush} & \shortstack{Toy\\Circuit} &  &  \\
\midrule
AE--MSE~\cite{nishida2024dcase} & $60.26$ & $59.70$ & $64.38$ & $57.47$ & $46.11$ & $54.33$ & $49.77$ & $55.35$ & $55.84$ & $55.41$ & $62.66$ & $52.46$ & $55.22$ & $51.03$ & $56.58$ & $64.27$ & $57.64$ & $56.51$ & $55.92$ \\
2024 No.1~\cite{lv2024aithu} & $\mathbf{69.12}$ & $63.52$ & $\mathbf{71.47}$ & $\mathbf{77.07}$ & $57.58$ & $65.08$ & $75.18$ & $\mathbf{67.82}$ & $63.55$ & $59.41$ & $63.32$ & $65.79$ & $67.63$ & $65.56$ & $\mathbf{89.04}$ & $67.59$ & $61.56$ & $66.24$ & $\mathbf{67.02}$ \\
2024 No.2~\cite{jiang2024thuee} & $58.26$ & $\mathbf{66.32}$ & $66.10$ & $61.63$ & $\mathbf{71.09}$ & $\mathbf{79.85}$ & $76.46$ & $67.78$ & $60.53$ & $62.48$ & $62.40$ & $63.89$ & $67.21$ & $\mathbf{66.66}$ & $86.97$ & $62.68$ & $61.96$ & $65.37$ & $66.55$ \\
2024 No.3~\cite{zhao2024conditional} & $52.50$ & $53.57$ & $55.09$ & $62.02$ & $69.73$ & $67.66$ & $51.84$ & $58.14$ & $53.68$ & $\mathbf{62.51}$ & $\mathbf{71.74}$ & $60.98$ & $65.50$ & $63.94$ & $72.70$ & $53.76$ & $58.79$ & $61.97$ & $59.99$ \\
Han (TASLP)~\cite{han2025generalized} & $64.19$ & $62.78$ & $65.36$ & $60.77$ & $59.01$ & $61.40$ & $78.80$ & $64.11$ & $60.94$ & $60.04$ & $68.37$ & $\mathbf{67.68}$ & $66.22$ & $65.59$ & $85.13$ & $68.15$ & $\mathbf{65.81}$ & $\mathbf{66.95}$ & $65.50$ \\
Rescaling (single)~\cite{wilkinghoff2025balance} & - & - & - & - & - & - & - & $60.6$ & - & - & - & - & - & - & - & - & - & $56.6$ & $58.53$ \\
\midrule
SynthASD & $61.50$ & $61.48$ & $67.55$ & $66.72$ & $56.18$ & $58.28$ & $\mathbf{79.07}$ & $63.65$ & $\mathbf{67.76}$ & $60.38$ & $56.04$ & $65.75$ & $\mathbf{69.74}$ & $65.34$ & $81.97$ & $\mathbf{71.19}$ & $61.73$ & $65.89$ & $64.75$ \\
\bottomrule
\end{tabular}}
\par\vspace{2pt}
\begin{minipage}{\textwidth}\footnotesize
SynthASD adds cluster representatives from the full candidate pool to the real training data. Its scores are three-run mean H-means (\%). External rows follow their published protocols. Bold marks the highest displayed mean in each column.
\end{minipage}
\end{table*}

\begin{table*}[!t]
\caption{Detection performance of SynthASD and published systems on DCASE 2025}
\label{tab:systems_2025}
\centering\scriptsize
\setlength{\tabcolsep}{1.5pt}
\renewcommand{\arraystretch}{1.14}
\resizebox{\textwidth}{!}{%
\begin{tabular}{@{}l|*{7}{c}|c|*{8}{c}|c|c@{}}
\toprule
\multirow{2}{*}{Model} & \multicolumn{7}{c|}{Development set} & \multirow{2}{*}{H-mean} & \multicolumn{8}{c|}{Evaluation set} & \multirow{2}{*}{H-mean} & \multirow{2}{*}{All H-mean} \\
\cmidrule(lr){2-8}\cmidrule(lr){10-17}
 & Bearing & Fan & Gearbox & Slider & ToyCar & ToyTrain & Valve &  & AutoTrash & \shortstack{Band\\Sealer} & \shortstack{Coffee\\Grinder} & \shortstack{Home\\Camera} & Polisher & \shortstack{Screw\\Feeder} & ToyPet & \shortstack{ToyRC\\Car} &  &  \\
\midrule
AE--MSE~\cite{nishida2025dcase} & $59.75$ & $49.90$ & $55.26$ & $55.68$ & $56.73$ & $55.73$ & $62.42$ & $56.26$ & $50.09$ & $51.39$ & $54.59$ & $58.47$ & $52.96$ & $64.25$ & $49.83$ & $\mathbf{56.73}$ & $54.43$ & $55.33$ \\
2025 No.1~\cite{wang2025myps} & $63.46$ & $55.07$ & $59.35$ & $58.91$ & $60.11$ & $59.39$ & $66.39$ & $60.20$ & $79.39$ & $59.39$ & $\mathbf{55.88}$ & $59.27$ & $63.04$ & $86.22$ & $59.49$ & $46.86$ & $\mathbf{61.63}$ & $60.91$ \\
2025 No.2~\cite{saengthong2025genrep} & $63.82$ & $49.89$ & $64.77$ & $\mathbf{63.95}$ & $62.79$ & $\mathbf{69.94}$ & $78.04$ & $63.74$ & $80.40$ & $60.62$ & $52.81$ & $52.35$ & $63.40$ & $80.33$ & $\mathbf{63.71}$ & $52.50$ & $61.57$ & $62.64$ \\
2025 No.3~\cite{yang2025fusion} & $63.41$ & $55.17$ & $57.54$ & $61.07$ & $59.37$ & $59.73$ & $64.90$ & $60.01$ & $81.38$ & $63.26$ & $49.94$ & $59.42$ & $\mathbf{70.18}$ & $\mathbf{88.95}$ & $55.57$ & $44.89$ & $61.20$ & $60.60$ \\
2025 No.4~\cite{fujimura2025discriminative} & $\mathbf{69.31}$ & $51.92$ & $68.19$ & $60.66$ & $59.54$ & $66.37$ & $\mathbf{88.94}$ & $\mathbf{64.85}$ & $73.41$ & $\mathbf{69.61}$ & $50.90$ & $\mathbf{60.53}$ & $60.64$ & $78.18$ & $57.24$ & $44.58$ & $59.99$ & $62.33$ \\
\midrule
SynthASD (random) & $63.32$ & $\mathbf{56.30}$ & $\mathbf{75.79}$ & $62.84$ & $\mathbf{63.31}$ & $54.14$ & $78.66$ & $63.82$ & $\mathbf{82.24}$ & $61.88$ & $53.68$ & $58.21$ & $57.64$ & $75.23$ & $59.58$ & $54.39$ & $61.53$ & $\mathbf{62.65}$ \\
\bottomrule
\end{tabular}}
\par\vspace{2pt}
\begin{minipage}{\textwidth}\footnotesize
SynthASD uses the configuration with the highest three-run mean All in Table~\ref{tab:training_regimes} for 2025. It adds 3,440 randomly sampled synthetic examples to real training data. SynthASD scores are three-run mean H-means (\%). External rows follow their published protocols. Bold marks the highest displayed mean in each column.
\end{minipage}
\end{table*}

%% file: sections/06_conclusion.tex
\section{Conclusion}
\label{sec:conclusion}

This paper studied how generated normal samples can compensate for the
scarcity and imbalance of normal training data in ASD. With
\textsc{SynthASD}, we showed that a conditional flow-matching generator
operating directly at the spectrogram level can generate training
samples for every machine--attribute condition, and that the selection of generated
samples is a design choice in its own right rather than a preprocessing
detail.

Across DCASE 2023--2025, adding selected synthetic samples consistently
improved detection over training on the original data, and on DCASE 2023
SynthASD achieved the highest evaluation and overall scores among the
compared systems, with the generated samples serving as a complement to
real data. The two selection methods
target different properties of the candidates, namely consistency with the
requested condition and acoustic diversity within it, and their relative
benefit varied across years. These findings suggest that improving the
training data is a practical complement to improving detector
architectures and pretrained representations.